\documentclass[journal=nalefd,manuscript=letter]{achemso}
\usepackage{graphicx}
\usepackage{amsmath}
\usepackage{amssymb}
\usepackage{bm}

\newcommand{\circled}[1]{\textcircled{\mbox{\small #1}}}

\author{Juan I. Climente}
\affiliation{Departament de Qu\'{\i}mica F\'{\i}sica i Anal\'{\i}tica,
Universitat Jaume I, E-12080, Castell\'o de la Plana, Spain}
\email{climente@uji.es}

\author{Josep Planelles}
\affiliation{Departament de Qu\'{\i}mica F\'{\i}sica i Anal\'{\i}tica,
Universitat Jaume I, E-12080, Castell\'o de la Plana, Spain}

\date{\today}

\title{ Origin of metastable excitons in multicolor-emitting heterostructured nanocrystals }


\begin{document}

\begin{abstract}

A number of recent experiments with heterostructured colloidal quantum dots and nanoplatelets display bicolor emission: 
 alongside the expected core band-edge resonance, shell band-edge emission takes place as well.
Unusually slow hole relaxation has been posited to be at the origin of this phenomenon.
 Here we simulate the hole dynamics in such systems in order to elucidate the precise underlying mechanism.
A simple effective-mass model of the hole relaxation, mediated by confined phonon modes,
shows that the hot-exciton hole cools down rapidly through a cascaded process, 
until it reaches the first state of the shell.
Under appropriate circumstances, such state is not delocalized all over the nanocrystal,
but localized in the shell instead. 
The resulting spatial separation from the core states gives rise to a phonon bottleneck.  
A metastable state results, which is responsible for the shell emission.
 Metastable electronic states are favored by deep band offsets, small cores, large shells and
abrupt heterostructure interfaces. 
 No potential barrier between the core and the shell is needed for them to build up.
These observations are in qualitative agreement with all the experimental trends reported in
the literature, thereby providing a unified mechanism 
which enables a rational design of multicolor emitting heteronanocrystals.

\end{abstract}

%
\begin{center}
\end{center}


\newpage

Upon photoexcitation, the vast majority of semiconductor nanocrystals experience fast non-radiative exciton cooling down to the band edge, 
where radiative emission may take place. This is a manifestation of the so-called Kasha's rule, observed in semiconductor
and molecular systems alike.\cite{Kasha} 
A number of recent experiments, however, challenge this picture.  
Two-color emission was observed in CdSe/CdS core/shell colloidal quantum dots under intense excitation.\cite{GallandNL}
In addition to the expected (red) CdSe band edge peak, a higher energy (green) peak showed up as well,
whose energy matched that of the CdS band edge.
It was speculated that the small potential barrier ($\sim$ 30 meV) building up between the wurtzite core
and the zinc-blende shell was contributing to a blockade of the hot hole relaxation from CdS into CdSe. 
This belief was reinforced by the fact that the CdS peak vanished when graded alloyed core/shell interfaces were used instead.
Similar two-color emission has been reported in spherical quantum wells (CdS/CdSe/CdS quantum dots).\cite{ZhaoACS}

In the last years, heterostructured nanoplatelets have emerged as a suitable platform for more systematic studies
on multicolor emission based on metastable excitons. 
The first observation was reported by Khan et al. when investigating CdSe/CdS/CdTe core/barrier/crown nanoplatelets.\cite{KhanACS}
Three-color emission, involving not only the indirect CdSe/CdTe exciton, but also CdSe and CdTe ones, was revealed
by photoluminescence spectroscopy. Again, the CdS potential barrier separating CdTe and CdSe domains was invoked 
as a chief factor suppressing hot hole relaxation into the CdTe crown, thus enabling the formation of metastable, 
radiative excitons in CdSe.
Soon after, however, Dabard and co-workers investigated CdSe/CdTe/CdSe core/crown/crown platelets, 
and realised that emission from the metastable CdSe exciton 
takes place even in the absence of a potential barrier
separating CdTe.\cite{DabardNC} 
The palette of dual emitting colors was expanded by using nanoplatelets made of different II-VI materials,\cite{DabardNS}
and ultra-narrow bicolor emission devices were developed with this technology.\cite{OhNL}

Initial insight into the mechanism behind multicolor emission of nanoplatelets was provided by Diroll et al.\cite{DirollNL}
Using time-resolved transient absorption experiments with CdSe/CdTe/CdSe platelets, it was established that 
the hot hole relaxation from CdSe into CdTe was unusually slow. Metastable CdSe states reached lifetimes 
of $\sim 1$ ns, which are comparable with those of radiative processes.
 k$\cdot$p theory calculations showed that hole states in such nanoplatelets often display binary localization, 
with core states strongly localized inside the CdTe domain, and low-energy crown states largely localized inside CdSe,
even if no potential barrier is present between the two materials.\cite{DabardNC,DirollNL}
It was postulated that the poor wavefunction overlap between core and crown states could suppress phonon-mediated decay,
this being a plausible explanation of the metastable hole states.\\

\begin{figure}[h]
\includegraphics[width=8cm]{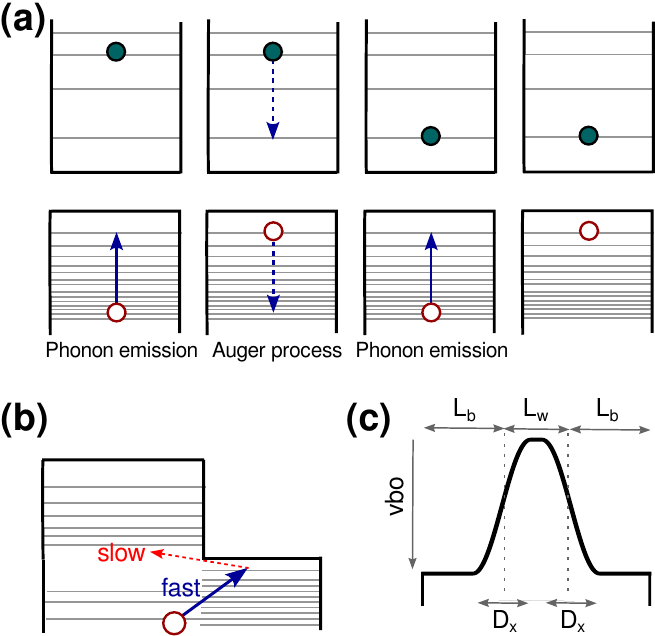}
\caption{
(a) Schematic of the exciton cooling mechanism in standard nanocrystals. 
Fast hole relaxation through phonon emission is followed by an Auger process,
whereby the electron transfers energy to the hole. The hot hole relaxes again
through phonon emission.
(b) Postulated mechanism for metastable hole states in heterostructured nanocrystals.
The hot hole relaxes to the first state of the barrier, whose wavefunction has poor 
spatial overlap with the core states. This creates a phonon bottleneck.
(c)
Schematic of the structure under study: a 1D core/shell system.
$L_w$ is the size of the potential well, $L_b$ that of the barrier,
$D_x$ is the width of the alloyed interface and $vbo$ the valence band offset.
}
\label{fig:schem}
\end{figure}

Metastable excitons are potential interest for different applications, not only as multicolor emitters
--where they offer a simplified route to white lightning\cite{FarooqAMI,OhNL,NizamogluAPL}-- 
but also for hot carrier extraction\cite{TisdaleSCI,DasACSEner},
 intraband emitting devices\cite{FaistSCI} or ratiometric sensing\cite{DemchenkoMAF}.
 Therefore, deeper understanding of their origin is of interest.
 Exciton cooling in standard (core-only) nanocrystals has been investigated thoroughly 
 with experiments and atomistic simulations.
 It is currently believed that the dominant mechanism is that illustrated in Figure \ref{fig:schem}(a).\cite{JasrasariaJCP}
 Hot exciton cooling starts with a phonon emission process relaxing the hole,
 because they are heavier than electrons, and hence more sensitive to changes in the nuclear configuration.
 An Auger-like process follows, whereby the hot electron transfers its energy to the hole. 
 In the last step, the hole relaxes again through phonon emission. 
 Both optical and acoustic phonons may participate in the process, although the former are thought
 to have greater influence because of their larger density of states.\cite{JasrasariaJCP}
 
 Refs.~\cite{DabardNC,DirollNL} postulate that the phonon-induced relaxation in heteronanocrystals may proceed somewhat differently.
 A metastable hole state can be formed through the process depicted in Fig.~\ref{fig:schem}(b). 
 That is, the hot hole first experiences a fast relaxation until it reaches the first state of the shell. 
 The wavefunction of this state has poor spatial overlap with core states, which should slow down the decay into the core.
 Several open questions remain however to be answered in order to confirm this mechanism.  
 Namely: 
 (i) Is the spatial separation of core and shell states really efficient in suppressing phonon emission?
 (ii) High-energy hole states, which are populated after photoexcitation with short wavelength pumps, 
 delocalize all over the nanocrystal.\cite{DirollNL}
 Does direct relaxation from these states into core ones outcompete the mechanism proposed in Fig.~\ref{fig:schem}(b)?
 (iii) Experiments evidence that two-color emission is fostered by the use of narrow cores\cite{KhanACS,DirollNL}
 and large crowns\cite{DabardNC,DabardNS}, but it is quenched by softened (alloyed) interfaces.\cite{GallandNL}
 Is the postulated mechanism consistent with all these observations?

In this work, we address the above questions by means of computational simulations.
A simple theoretical model is developed, which provides an intuitive description of the main physical 
factors at play, while offering qualitative answers.
A detailed description of the model is given in the Supporting Information. 
Here we summarize the main aspects.
 Hole states are modeled with a one-dimensional effective mass Hamiltonian,
for the potential profile shown in Fig.~\ref{fig:schem}(c). That is, 
a core/shell or core/crown structure defined by a potential well of length $L_w$, surrounded by barriers of length $L_b$
and height set by the valence band offset ($vbo$), and a softened interface potential of width $D_x$.
The interaction with confined optical phonon modes is described with a one-dimensional Frolich Hamiltonian:\cite{Stroscio_book} 
\begin{equation}
	H_{Fr}^{1D} = \beta \, 
	\left( 
	\sum_{m=1,3,5\ldots} \frac{\cos{(q_m x)}}{q_m} + 
	i \sum_{m=2,4,6\ldots} \frac{\sin{(q_m x)}}{q_m}
	\right) \,
	(b_m + b_{-m}^\dagger).
	\label{eq:Fr}
\end{equation}
\noindent In this expression, $\beta$ a material-dependent constant, 
$b_{m}$ and $b_m^\dagger$ phonon annihilation and creation operators,
and $q_m=m\,\pi/L$ the quantized phonon momentum 
($L$ is the system length, $L=L_w+2 L_b$).
 $H_{Fr}^{1D}$ is integrated within Fermi's golden rule to estimate phonon-mediated decay rates.
 \begin{equation}
	 \Gamma_{i \rightarrow j}(E) = \frac{2\pi}{\hbar}\, 
	 \left| \langle j | H_{Fr}^{1D} | i \rangle \right|^2\, \delta(E-E_{ij}) \, n_B.
	\label{eq:rate}
 \end{equation}
 Here, $E$ is the phonon energy, $|i\rangle$ and $|j\rangle$ are the hole states, the delta function accounts for the resonance condition
 and $n_B$ for the phonon population. 
 Following Ref.~\cite{JasrasariaJCP}, we replace the dispersionless (monochromatic) longitudinal optical phonon mode of
 bulk systems by a broad band spanning down to small energies, which is a consequence of the nanocrystal confinement.
That is, we calculate:
\begin{equation}
	\Gamma_{i \rightarrow j} = \int \Gamma_{i \rightarrow j}(E) \, \rho(E)\,dE,
\end{equation}
\noindent with $\rho(E)$ the density of phonon states. 
For our qualitative description, we take $\rho(E)$ a constant, energy-independent density.
In this simple approximation, transition rates are solely a consequence of the hole
wavefunction coupling to phonon modes, with no energy resonance restrictions. 
This is consistent with the absence of phonon bottlenecks in standard nanocrystals,
despite the discrete electronic structure.\cite{BozyigitNAT}
 The value of $\rho$ is fitted for lifetimes to be in the order of nanoseconds.
This must be taken as an arbitrary unit of time, as our goal is to understand trends, 
rather than to provide quantitative estimates.
The dynamics of the system is then simulated by solving the detailed balance equations
for all possible transitions between hole states.
 In all the simulations, zero temperature is assumed, so that only phonon emission occurs. 
It is in this (cryogenic) temperature regime that multi-color emission is most evident.\cite{DabardNC}
A final comment is worth about the model. Even if we consider polar coupling of holes to optical phonons,
the main effects we will report are largely shared if acoustic phonons (coupled through deformation potential) 
are considered instead.  This is because both interactions rely on the phonon-hole wavefunction overlap,
which is formally the same, and the relaxed resonance condition we have assumed is largely shared by acoustic phonons.\cite{JasrasariaJCP,BozyigitNAT}

\begin{figure}[h]
\includegraphics[width=8cm]{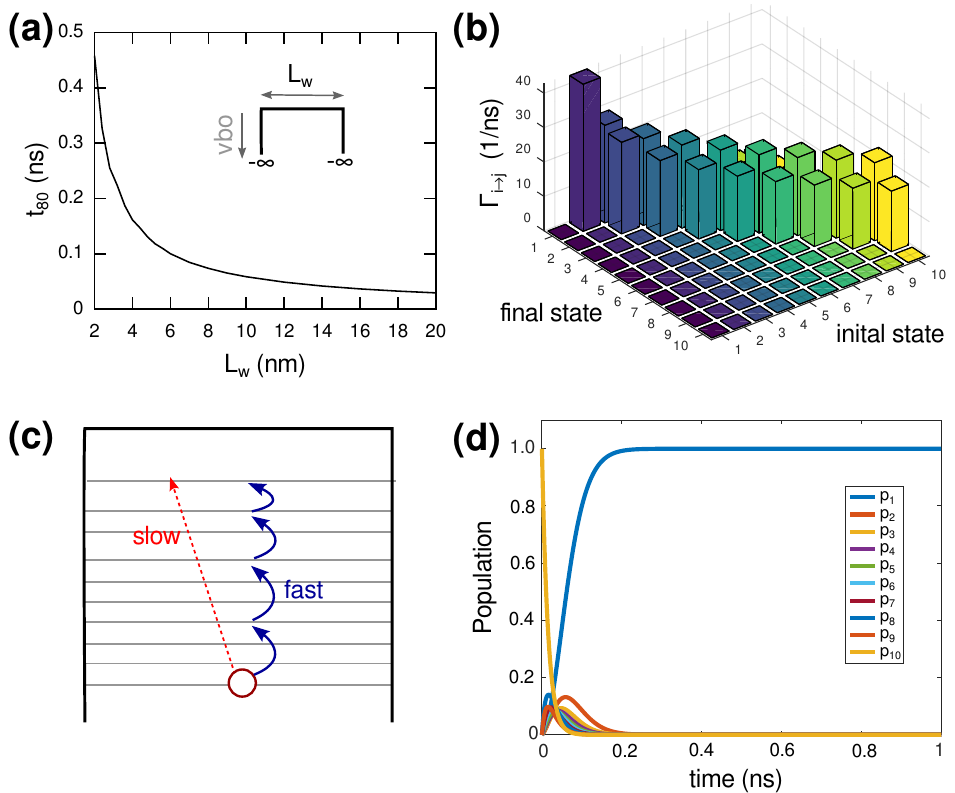}
\caption{
Hole relaxation dynamics in core-only nanocrystals.
(a) Time required for the hole ground state population to reach 80\%.
The relaxation speeds up with increasing well width. 
(b) Relaxation rate between individual hole states.
Transitions are fast between states with similar quantum number only.
(c)
Schematic showing that cascaded emission processes prevail over direct relaxation
to the ground state, as inferred from panel b.
(d)
Population of hole states as a function of time, in a quantum dot with $L_w=6$ nm. 
The transfer of population from the initial state $|10\rangle$ to
the ground state $|1\rangle$ is fast, with intermediate states being
short-lived.
In all the calculations, initially only the $|n_i\rangle=|10\rangle$ state is populated.
}
\label{fig:core}
\end{figure}

Before addressing heterostructured nanocrystals, we study hole relaxation
inside core-only structures. A quantum box of width $L_w$ is considered,
where initially only the tenth state ($|n_i\rangle=|10\rangle$) is populated. 
Figure \ref{fig:core}(a) shows the time needed for the hole ground state to
accumulate 80\% of the population, $t_{80}$. As can be seen, 
the decay speeds up with the size of the box. 
This is largely due to the $1/q_m$ dependence
of the Frolich Hamiltonian, shown in Eq.~(\ref{eq:Fr}), which introduces
a linear dependence of $\Gamma_{i\rightarrow j}$ on $L$.
A second observation of interest is shown in Fig.~\ref{fig:core}(b).
Here, the transition rates between individual hole states are plotted
 (recall only emission is considered). 
Transitions are fast to hole states $|n_j\rangle$ with similar quantum numbers 
(e.g. from $|10\rangle$ to $|9\rangle$ or $|8\rangle$), and slow down
as $\Delta n=n_i-n_j$ increases. This is a consequence of the quasi-selection rules
of $\langle n_j | \cos(q_m x) | n_i \rangle$ 
and
 $\langle n_j | \sin(q_m x) | n_i \rangle$ 
 matrix elements for particle-in-box functions, 
 which determine the efficiency of carrier-phonon coupling.
 The implication of this result is schematically depicted in Fig.~\ref{fig:core}(c).
 Namely, hole decay to the ground state is faster through a cascaded process
 involving neighbor states, rather than direct decay to distant states.
 The resulting hole dynamics is shown in Fig.~\ref{fig:core}(d).
 One can see that the initially occupied state, $|10\rangle$,
 transfers its population rapidly to the ground state, $|1\rangle$,
 through short-lived intermediate states.
 This basic picture of carrier decay will likely be altered by surface effects in actual core-only quantum dots,\cite{JasrasariaJCP,BozyigitNAT}
 but it remains key to understand the relaxation process in the heterostructured nanocrystals we study next, where mechanical stabilization and chemical passivation of the surface is at work.
 \\

\begin{figure}[h]
\includegraphics[width=16cm]{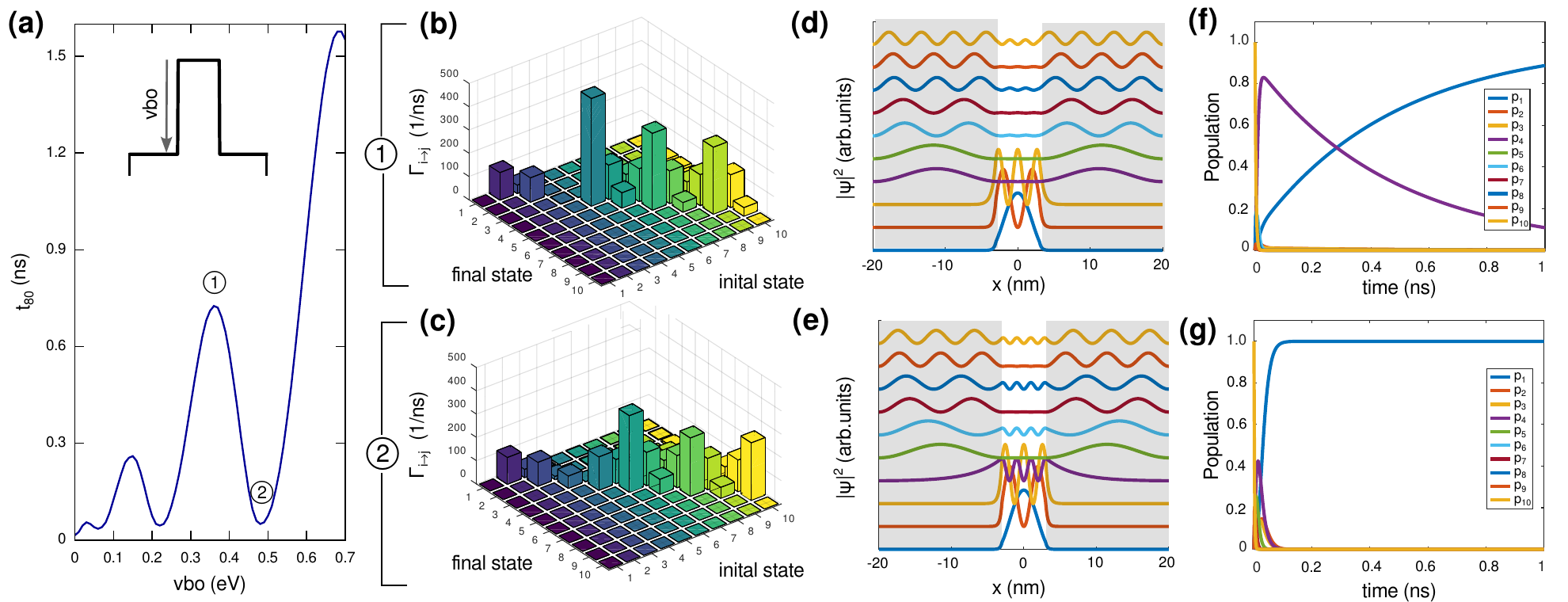}
	\caption{
Effect of the band offset on the hole relaxation dynamics in heteronanocrystals.
(a) Time required for the hole ground state population to reach 80\%.
Periodic maxima and minima show up, such as those labeled with
\circled{1} and \circled{2}. 
%
(b) Relaxation rate between individual hole states at the maximum \circled{1}.
Notice the formation of a phonon bottleneck between states $|4\rangle$ and $|3\rangle$. 
(c) Same for the minimum \circled{2}. The bottleneck has vanished.
(d,e) Charge densities of the first 10 hole states at \circled{1} and \circled{2}, respectively. 
Grey-shaded areas highlight the barrier region.
In (d), a clear spatial decoupling between the last state of the well ($|3\rangle$) 
and the first one of the barrier ($|4\rangle$) is observed. 
(f,g) Population of hole states as a function of time, at \circled{1} and \circled{2}, respectively. 
In (f), state $|4\rangle$ arises as a metastable state, which is a consequence of the phonon bottleneck.
In all cases, the core has $L_w=6$ nm and the barrier $L_b=17$ nm, with a sharp interface in
between ($D_x=0.1$ nm).
	}
\label{fig:bo}
\end{figure}

 The hole decay in nanocrystals undergoes drastic changes when a 
 confining shell is added around the core.  Figure \ref{fig:bo} studies
 the effect of adding a potential barrier with varying band offset, $vbo$.
 Fig.~\ref{fig:bo}(a) shows the time needed for the (core) ground state to collect 80\%
 of the population, when the initial state ($|10\rangle$) is well beyond 
 the band offset.
 Periodic maxima and minima are formed. The maxima, which become more
 pronounced with increasing $vbo$, display decay times $t_{80}$ at least
 one order of magnitude longer than the minima. 
 To understand their nature, we select the maximum labeled by \circled{1} 
 ($vbo=0.36$ eV) and the minimum labeled by \circled{2} ($vbo=0.48$ eV).
 Figs.~\ref{fig:bo}(b) and (c) compare the relaxation rates between individual
 states of \circled{1} and \circled{2}, respectively.
 The critical difference is that in (b), the transition rates from 
 states $|4\rangle$ to $|3\rangle$ is severely suppressed. 
 This creates two uncoupled blocks of transitions: one involving
 states from $|10\rangle$ to $|4\rangle$, and another from 
 $|3\rangle$ to $|1\rangle$.
 As shown in Fig.~\ref{fig:bo}(d), where the charge densities of hole states
 are plotted, the first block corresponds to states mostly confined in the barrier 
 (gray shaded area) while the second one corresponds to states in the well (white area). 
 In other words, a phonon bottleneck is formed between shell and core states.
 
 The phonon bottleneck arises because states $|4\rangle$ 
 (first state of the barrier, purple line)
 and $|3\rangle$ (last state of the core, orange line) 
 have negligible spatial overlap,
 which suppresses the matrix element in Eq.~(\ref{eq:rate}). 
 One should note that this is not necessarily the case with high-energy hole states.
 For example, state $|10\rangle$ (top-most in Fig.~\ref{fig:bo}(d)) deposits some
 charge density in the core region. Phonon coupling to core states could in principle be expected. 
 However, the cascaded nature of the hole decay leads to fast accumulation in $|4\rangle$, rather
 than direct decay into the core. 
 This behavior is confirmed by the time dependence of the hole population,
 which is plotted in Fig.~\ref{fig:bo}(f). The initial population of $|10\rangle$
 is quickly transferred to $|4\rangle$. The latter forms a metastable state
 that transfers the population to core states at a slow pace.

 On the other hand, the origin of the minimum $\circled{2}$ can be understood from the
 charge densities in Fig.~\ref{fig:bo}(e). For this band offset, state 
 $|4\rangle$ (purple line) is half inside the potential well, 
 half inside the potential barrier. 
 It then bridges shell and core states in the relaxation process, 
 enabling a fast decay into the ground state, Fig.~\ref{fig:bo}(g).
 It follows that the minimum corresponds to a core-only-like system,
 while the maximum is a feature added by the shell. 

 The oscillations we report in Fig.~\ref{fig:bo}(a) will likely
 be blurred in experiments because our model is very simple.
 However, the central idea explains the key empirical observation so far:
 the addition of a confining shell promotes metastable states 
 through spatial separation of core and shell states,
 even in the absence of a potential barrier in between.\cite{GallandNL,ZhaoACS,KhanACS,DabardNC,DabardNS,DirollNL}
 The figure further reveals that metastable states become 
 longer lived with increasing band offset. 
 This result is consistent with the fact that experiments show metastable holes.\cite{DirollNL} 
 Electrons, which are in general less confined, are only exceptionally metastable.\cite{KhanACS}
 

 The enhanced metastability for large band offsets can be understood from the interface boundary conditions. 
  Within Ben Daniel-Duke's conditions, the continuity of the normal envelope velocities between well and barrier domains implies 
  $\frac{1}{m^*_w}\,\Psi_{w}'=\frac{1}{m^*_b}\,\Psi_{b}'$.
  where $\Psi_w$ and $\Psi_b$ are the wavefunctions in the well and barrier, 
  while $m^*_w$ and $m^*_b$ are the corresponding effective masses.
  The boundary condition can be rewritten in terms of local linear momenta 
  as $\frac{1}{m^*_w}\,k_w\,\Psi_w = \frac{1}{m^*_b}\,k_b\,\Psi_b$,
  %
  where $k_w \sim \sqrt{2 m^*_w E}/\hbar$ 
  and $k_b \sim \sqrt{2 m^*_b (E-V)}/\hbar$, 
  with the potential $V=vbo$.
  For the first states of the shell $(E - vbo) \approx 0$, and then  $k_w \gg k_b$. 
  Consequently, the amplitude of the wavefunction inside the well ($\Psi_w$) strongly decreases. 
  This flattening is more pronounced for deep band offsets, when $k_w$ is greater.

\begin{figure}[h]
\includegraphics[width=16cm]{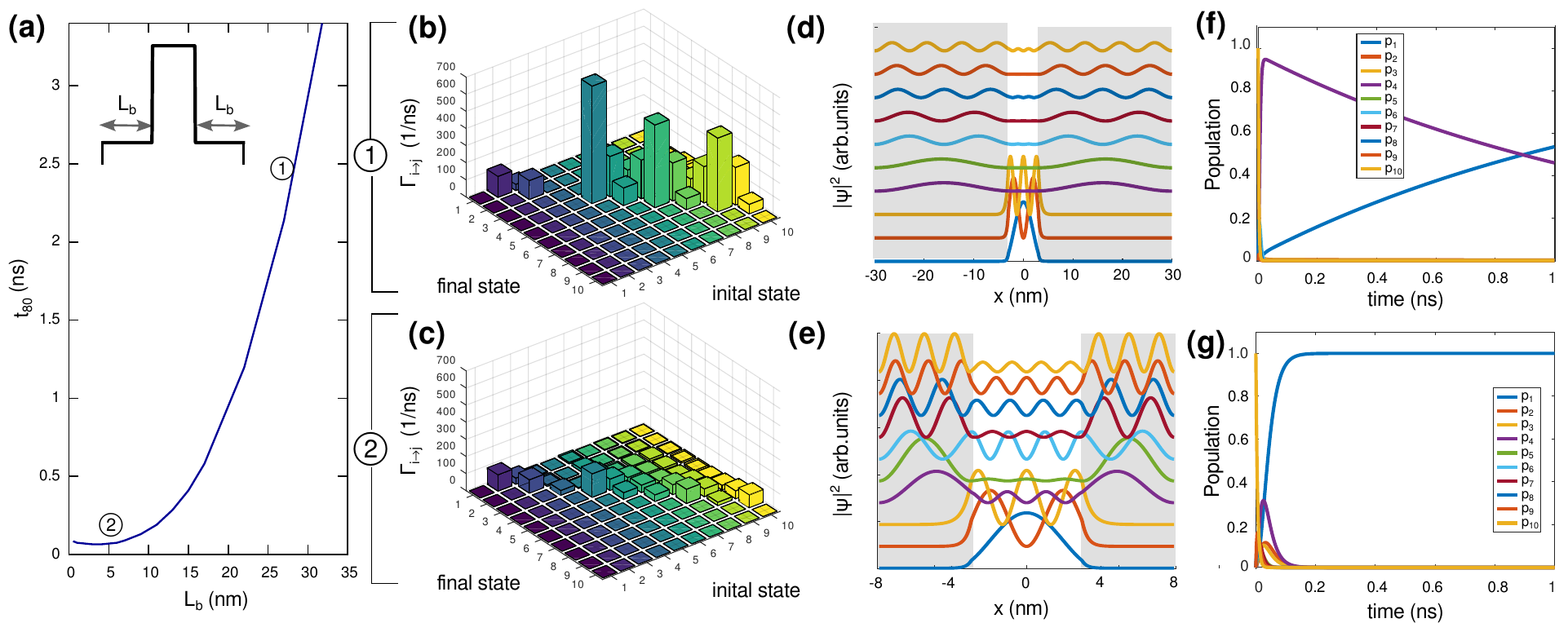}
	\caption{
Effect of the potential barrier length on the hole relaxation dynamics in heteronanocrystals.
(a) The time required to populate the hole ground state increases with $L_b$. 
\circled{1} and \circled{2} are selected distances to study
slow and fast decays, $L_b=27$ nm and $L_b=5$ nm respectively.
(b) Long barriers exhibit a phonon bottleneck (suppressed transition from $|4\rangle$ to $|3\rangle$).
(c) Short barriers imply overall slower rates, but the phonon bottleneck is lost.
(d) Long barriers facilitate the formation of excited states localized mostly in the barrier.  
(e) Short barriers make excited states delocalize all over the system (well and barrier), which lifts the relaxation bottleneck.
(f) Metastable states become long-lived for large $L_b$, 
(g) and short-lived otherwise.
In all the simulations of this figure, $L_w=6$ nm, $vbo=0.4$ eV and $D_x=0.1$ nm.
	}
\label{fig:bar}
\end{figure}

 To validate further our model, we next investigate the influence of the barrier length on the lifetime of metastable states.
 As mentioned before, experiments indicate that two-color emission is more pronounced for wide barriers.\cite{DabardNC,DabardNS}
 This is precisely what we infer from Figure \ref{fig:bar}. 
 The time required for the hole to decay to its ground state increases with $L_b$, Fig.~\ref{fig:bar}(a).
 This is sharp contrast with core-only systems, where increasing the size reduced $t_{80}$ (recall Fig.~\ref{fig:core}(a)).
 To understand the effect of $L_b$, we select a long barrier and a short barrier structure to analyze their differences.
 These are labeled as \circled{1} and \circled{2} in the figure. 
 %
 Comparing Figs.~\ref{fig:bar}(b) and \ref{fig:bar}(c), one can see that only the long barrier structure presents a phonon bottleneck
 (from state $|4\rangle$ to $|3\rangle$). The short barrier structure has overall slower relaxation rates, 
 as expected from the $1/q_m \propto L$ dependence of the Frolich coupling. However, the phonon bottleneck, 
 which is ultimately responsible for the formation of a metastable state, has vanished.
 This difference can be traced back to the charge densities in each case. In long barrier structures, Fig.~\ref{fig:bar}(d),
 a binary localization is possible: core states are inside the potential well and shell states in the potential
 barrier (gray-shaded area). Conversely, in short barrier structures, 
 high-energy states delocalize all over the well and barrier regions, Fig.~\ref{fig:bar}(e),
 because the confinement energy in the barrier region is too high.
  The formation of the phonon bottleneck has conspicuous implications in the hole dynamics.
  When absent, the population is rapidly transferred from $|10\rangle$ to $|1\rangle$, Fig.~\ref{fig:bar}(g). 
  When present, a long-lived metastable state builds up during the decay process ($|4\rangle$ in Fig.~\ref{fig:bar}(f)).\\

\begin{figure}[h]
\includegraphics[width=8cm]{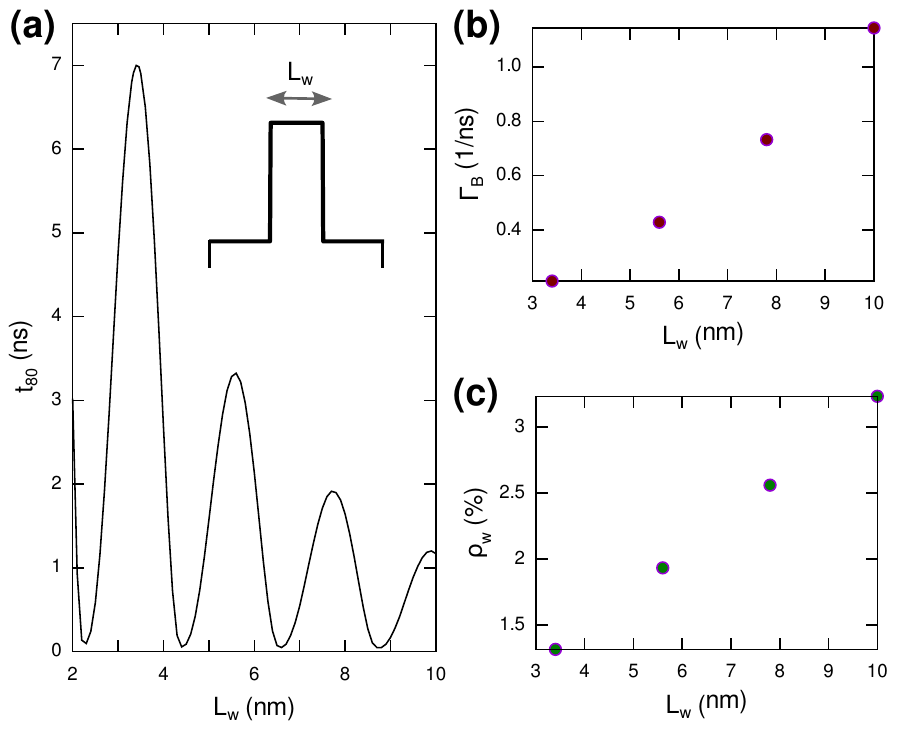}
	\caption{
Effect of the potential well length on the hole relaxation dynamics in heteronanocrystals.
(a) The time required to populate the hole ground state increases with decreasing $L_w$, 
with periodic maxima corresponding to additional hole states trapped in the well.
(b) Relaxation rates from the first state of the barrier to the last one of the core,
at the position of the maxima.
(c) Percentage of hole charge density inside the well for the first state of the barrier.
It decreases with decreasing $L_w$, which is consistent with the slower decay times.
In all the simulations, $L=30$ nm, $vbo=0.4$ eV and $D_x=0.1$ nm.
	}
\label{fig:well}
\end{figure}

  The influence of the core size has been shown empirically to be the opposite from that of the barrier,
  with narrow potential wells favoring multicolor emission.\cite{KhanACS,DirollNL}
  This feature is also explained with our model. Figure \ref{fig:well}(a) shows that increasing $L_w$ in
  a heterostructure gives rise to alternating maxima and minima in $t_{80}$.
  Each maximum corresponds to one additional hole state being trapped into the potential well.
  Its isolation from the barrier states gives rise to a phonon bottleneck.
  The minima, in turn, correspond to half-trapped states. 
  The general trend is that the narrower $L_w$, the higher the maximum
  (i.e. the longer the time needed to reach the hole ground state),
  in line with the experiments.
  This behavior can be traced back to the relaxation rates for the bottleneck transition
  (from the first state in the shell to the last one in core) in each maximum, $\Gamma_B$.
  Fig.~\ref{fig:well}(b) shows that narrow $L_w$ values lead to slower $\Gamma_B$. 
  This is largely due to the spatial localization of hole states.
  Fig.~\ref{fig:well}(c) illustrates the percentage of the first barrier state localized inside the well, $\rho_w$.
  A clear trend is observed that the narrower $L_w$, the smaller $\rho_w$. 
  A reduced core/shell wavefunction overlap results, which stimulates the phonon bottleneck.
  Again, this result can be rationalized from the interface boundary conditions mentioned above,
  $\frac{1}{m^*_w}\,k_w\,\Psi_w = \frac{1}{m^*_b}\,k_b\,\Psi_b$.
  The narrower $L_w$, the greater $k_w$. As the ratio $k_w/k_b$ increases, the amplitude of the barrier
  state in the well, $\Psi_w$, decreases.\\

\begin{figure}[h]
\includegraphics[width=16cm]{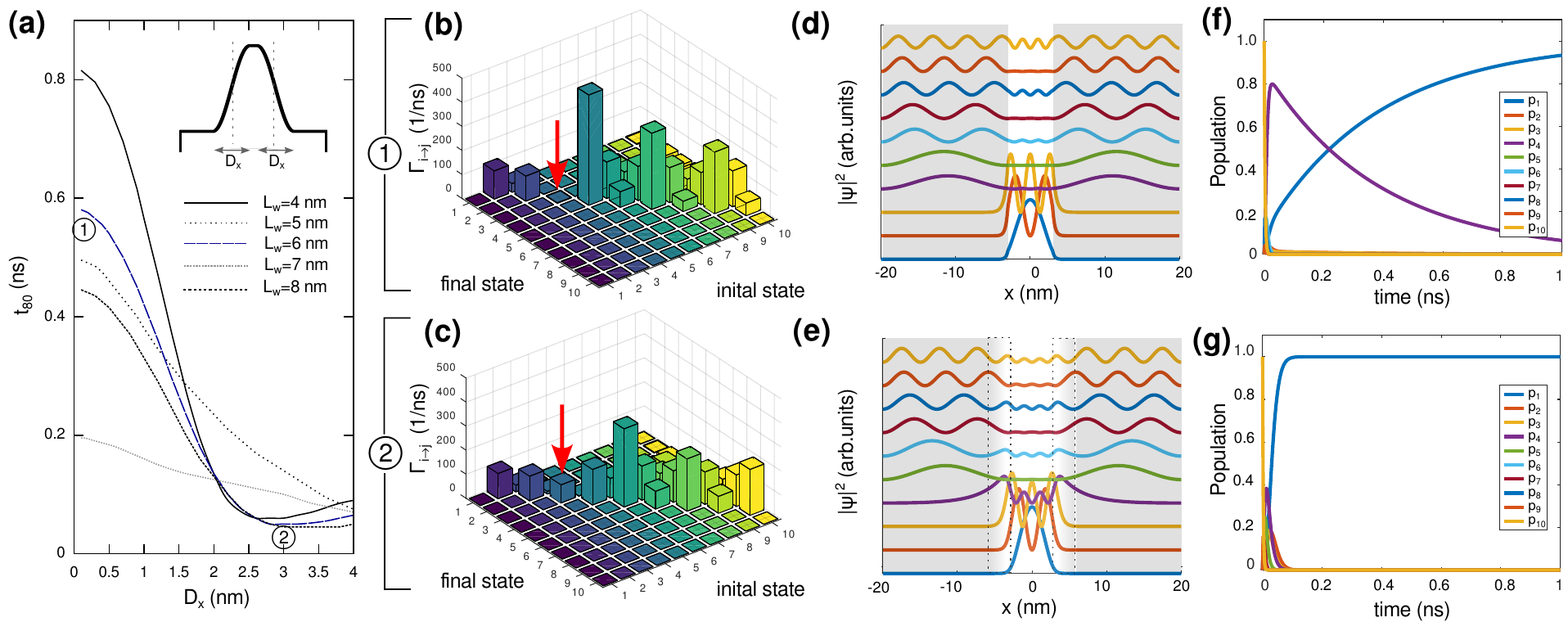}
	\caption{
Effect of the interface profile on the hole relaxation dynamics in heteronanocrystals.
(a) The time required to populate the hole ground state increases for sharp interfaces (small $D_x$).
The potential well size, $L_w$, does not change this qualitative trend.
Sharp ($D_x=0.1$ nm, \circled{1}) and smooth ($D_x=3$ nm, \circled{2}) interfaces are selected to analyze. 
(b) Sharp interfaces enable the phonon bottleneck (here, suppressed transition from $|4\rangle$ to $|3\rangle$, see red arrow),
which is however lost for a smooth interface, red arrow in panel (c).
(d) Sharp interfaces facilitate the binary localization of states either in the well or in the barrier.
(e) Smooth interfaces blur the separation between well and barrier. Hole states of the core and the shell
overlap in this region, highlighted by dotted rectangles in the figure. See in particular state $|4\rangle$ (purple line).
(f) Metastable states are observed for sharp interfaces, 
(g) but they are missing in smooth ones.
In all the simulations of this figure, $L=20$ nm and $vbo=0.4$ eV. 
		.
	}
\label{fig:alloy}
\end{figure}

The last empirical observation we address is the suppression of two-color emission in CdSe/CdS nanocrystals
upon growth of alloy-graded core/shell interfaces.\cite{GallandNL}
The interpretation of this behavior can be found in Figure \ref{fig:alloy}. 
Fig.~\ref{fig:alloy}(a) shows that changing from sharp (small $D_x$) to smooth (large $D_x$) interfaces
shortens the time needed for the hole to reach the ground state.
 Different potential well sizes ($L_w$) have different sensitivity, but the qualitative trend is general.
This is because smooth interfaces create a hybrid potential between the well and barrier, see inset in Fig.~\ref{fig:alloy}(a).
As a consequence, states are no longer localized either in the well or in the barrier, but they share the intermediate region.
This can be seen in Fig.~\ref{fig:alloy}(e), especially for state $|4\rangle$ (purple line). 
Because the spatial overlap is now substantial, the phonon bottleneck is lifted, cf. red arrow in Fig.~\ref{fig:alloy}(c)
with that in Fig.~\ref{fig:alloy}(b).
 Metastable states are then missing, Fig.~\ref{fig:alloy}(g), and so is two-color emission.
 This is in clear contrast with the behavior of nanocrystals with abrupt interfaces, Figs.~\ref{fig:alloy}(b,d,f).\\

In view of the above results, we argue that metastable excitons in II-VI core/shell quantum dots\cite{GallandNL},
spherical quantum wells\cite{ZhaoACS} and core/crown nanoplatelets\cite{KhanACS,DabardNC,DabardNS,OhNL,DirollNL} share a common origin, namely the spatial
separation of the first hole state in the shell from those in the core, which slows down phonon-induced decay. 
All the systems benefit from large (bulky) potential barriers, small potential wells and deep band offsets (for the valence band).
We have shown that these factors favor the spatial decoupling of core and shell states.
 This is not a material specific property, but a general consequence of quantum confinement in heterostructures,
 present in a fundamental particle-in-box model. A relevant implication is that metastable excitons are not
 restricted to Cd chalcogenides, which are the systems where they have been reported so far, but can be expected
 in other heteronanocrystals, such as III-V ones.
 They are not restricted to metastable holes, either. Metastable electrons can be expected, provided the
 conduction band offset is deep enough.\\

 It should be noted that, for all the bicolor emitting nanocrystals reported to date, experiments show that
 the intensity of the metastable exciton emission increases with the pump power fluence.\cite{GallandNL,ZhaoACS,DabardNC,DabardNS,OhNL,DirollNL}
 Early studies suggested a dynamic hole blockade mechanism was responsible for this,\cite{GallandNL}
 but in nanoplatelets the hole addition energy was shown to be too small to make a difference.\cite{DabardNC}
 At this regard, we stress that the same factors decoupling core and shell states influence Auger decay as well.
 Small cores and abrupt interfaces imply fast Auger rates\cite{CraggNL,ClimenteSMALL}.
 By contrast, bulky shells imply slow Auger rates.\cite{ClimenteSMALL,GarciaSantamariaNL}
 Consequently, multiexcitons which decay into the core will dissociate to produce high-energy excitons.
 These will decay again through the mechanism described in Fig.~\ref{fig:schem}.
 Chances that they are captured in a metastable state of the shell by the phonon bottleneck are then multiplied,
 which explains the increased ratio of high-energy emission.
 This process of multiexciton recycling offers an opportunity to reduce energetic losses induced by Auger recombination
 in nanocrystals under intense illumination.

\section{Methods}

Here we describe the model and parameters used in the simulations.
A free-access Octave / Matlab version of the resulting 
computational code can be found in Ref.~\cite{code_ph}.

We consider a hole confined in a 1D box,
described by the single-band k$\cdot$p Hamiltonian:
\begin{equation}
H = - \frac{\hbar^2}{2}\, \nabla \frac{1}{m^*(x)} \nabla + V(x).
\label{eq:H}
\end{equation}
\noindent The effective mass, $m^*(x)$, and potential, $V(x)$,
 are set by the schematic shown in Fig.~\ref{fig:schem}(c). 
Thus, a well material of length $L_w$ is
surrounded by a barrier material of length $L_b$ on both sides
(total size $L=L_w+2L_b$).
The material composition varies gradually (sinusoidally) 
between the two materials, in a region of thickness $D_x$ 
around the interface. 
The potential is then given by:
\begin{equation}
	V(x) = 
	\left[
	\begin{array}{cl}
		vbo\, & \text{if $ -L_b -\frac{L_w}{2}  < x < -\frac{L_w}{2} -\frac{D_x}{2}$ } \\ 
		\frac{vbo}{2} - \sin{\frac{\pi (x+L_w/2)}{D_x}}\,\frac{vbo}{2} \, & \text{if $ -\frac{L_w}{2}-\frac{D_x}{2} < x < -\frac{L_w}{2}+\frac{D_x}{2}$ } \\ 
		0\, &  \text{if $ -\frac{L_w}{2} + \frac{D_x}{2} < x < \frac{L_w}{2}-\frac{D_x}{2}$ } \\
		\frac{vbo}{2} + \sin{\frac{\pi (x-L_w/2)}{D_x}}\,\frac{vbo}{2} \, & \text{if $ \frac{L_w}{2} - \frac{D_x}{2} < x < \frac{L_w}{2}+\frac{D_x}{2}$ } \\ 
		vbo\, & \text{if $\frac{L_w}{2}+\frac{D_x}{2} < x < \frac{L_w}{2} + L_b$ }. 
	\end{array}
		\right.
\end{equation}
\noindent with $vbo$ the valence band offset between the two materials.
An analogous expression is used for $m^*(x)$.
Hamiltonian (\ref{eq:H}) is integrated numerically using finite differences.

The interaction of hole states with phonon modes is described using a quasi-1D Frolich Hamiltonian for a system of length $L$, 
whose width and depth is set by a single unit cell of length $a$.
 The confinement along $x$ imposes boundary conditions on the 1D phonon modes.
A quantized phonon momentum $q_m=m\,\pi/L$ results, with $m$ an integer number,
and the bulk plane wave ($e^{iqx}$) is restricted to a combination of
sine and cosine functions fulfililng the boundary conditions:\cite{Stroscio_book} 
\begin{equation}
	H_{Fr}^{1D} = \beta \, 
	\left( 
	\sum_{m=1,3,5\ldots} \frac{\cos{(q_m x)}}{q_m} + 
	i \sum_{m=2,4,6\ldots} \frac{\sin{(q_m x)}}{q_m}
	\right) \,
	(b_m + b_{-m}^\dagger).
	\label{eq:Fr2}
\end{equation}
\noindent In this expression, 
$b_{m}$ and $b_m^\dagger$ are phonon annihilation and creation operators.
and $\beta$ a material-dependent constant:\cite{Hamaguchi_book}
\begin{equation}
	\beta = i\, 
	\sqrt{ \frac{e^2 \, \hbar \omega_{LO}}{2\,\epsilon_0\, L\, a^2}\, 
	\left(
	\frac{1}{\kappa_{\infty}} - \frac{1}{\kappa_0}
	\right)
	}.
\end{equation}
$e$ stands for the fundamental charge, $\hbar \omega_{LO}$ for the longitudinal optical phonon energy,
$\epsilon_0$ for the vacuum permittivity, $L \, a^2$ is the volume of the 
quasi-1D system, $\kappa_\infty$ and $\kappa_0$ are the relative dielectric constants in
the dynamic and static limit.

 $H_{Fr}^{1D}$ is integrated within Fermi's golden rule to estimate phonon-mediated decay rates.
 \begin{equation}
	 \Gamma_{i \rightarrow j}(E) = \frac{2\pi}{\hbar}\, 
	 \left| \langle j | H_{Fr}^{1D} | i \rangle \right|^2\, \delta(E-E_{ij}) \, n_B.
	\label{eq:rate2}
 \end{equation}
 Here, $E$ is the phonon energy, $|i\rangle$ and $|j\rangle$ are the hole states, the delta function accounts for the resonance condition
 and $n_B$ for the phonon (Bose-Einstein) population.
 Following Ref.~\cite{JasrasariaJCP}, we replace the dispersionless longitudinal optical phonon mode of
bulk systems by a broad band spanning down to small energies, which is a consequence of the nanocrystal confinement.
That is, we calculate:
\begin{equation}
	\Gamma_{i \rightarrow j} = \int \Gamma_{i \rightarrow j}(E) \, \rho(E)\,dE,
\end{equation}
\noindent with $\rho(E)$ the density of phonon states. 

The dynamics of the system is then simulated by solving the transition balance equations. 
Defining $\mathbf{P}=(p_1,p_2,\ldots p_N)^T$, where $p_i$ is the population of a hole states $|i\rangle$ at a given time $t$, 
the system of equations reads:
\begin{equation}
	\frac{d\mathbf{P}}{dt} = \mathbf{\Gamma}\, \mathbf{P},
	\label{eq:dyn}
\end{equation}
\noindent where the off-diagonal terms of the matrix $\mathbf{\Gamma}$ 
are the rates $\Gamma_{i \rightarrow j}$, and the
diagonal terms are $\Gamma_{ii} = - \sum_{j \neq i} \Gamma_{i \rightarrow j}$,
 which ensures that $\sum_{i=1}^N p_i(t)=1$. 
The populations at a time $t$ are then given by: 
\begin{equation}
\mathbf{P}(t) = e^{\Gamma t}\, \mathbf{P_0},
\label{eq:P}
\end{equation}
\noindent with $\mathbf{P}_0$ the initial populations.
Equation (\ref{eq:P}) is solved numerically using a Runge-Kutta method.\\

In the simulations, unless otherwise noted, the parameters we use are as follows.
Effective masses $m^*_w=0.2\,m_0$ and $m^*_b=0.4\,m_0$ are used in the well and
barrier, respectively. 
The band offset is $vbo=0.4$ eV. 
These values correspond roughly to a CdTe/CdSe heterostructure. 
Constant values of $\hbar \omega_{LO}=25$ meV, $k_{\infty}=6.3$, $k_0=9.3$ 
and $a=0.608$ nm (close to those of CdSe) are used all over the nanocrystal. 
The default graded interface thickness is $D_x=0.1$ nm (sharp). 
The phonon density of states is taken as 
a constant, $\rho(E)=10^{-6}$ meV$^{-1}$. As mentioned in the main text,
this is just a fitting parameter for hole state lifetimes to be in the 
order of nanoseconds (comparable to radiative lifetimes).
At $t=0$, we consider only the tenth hole state 
is occupied. That is, $p_{10}=1$ and $p_{1}, p_{2},\ldots,p_{9}=0$.
In all the simulations, zero temperature is assumed, so that only phonon emission occurs. 
%

\bibliography{bib}

\end{document}